\documentclass[%
 reprint,
superscriptaddress, 
 amsmath,amssymb,
 aps,
prl, onecolumn
]{revtex4-2}

\usepackage[left=0.9in,right=0.9in,top=0.9in,bottom=0.9in]{geometry}

\usepackage{graphicx}
\usepackage{dcolumn}
\usepackage{bm}
\usepackage{braket}
\usepackage{mathrsfs}  
\DeclareMathOperator{\Tr}{Tr}
\usepackage{multirow}
\usepackage{relsize}
\usepackage[colorlinks=true, linkcolor=blue, citecolor=blue, urlcolor=black
]{hyperref}%
\usepackage{amsthm}
\usepackage{enumitem} 
\usepackage{xcolor}
\theoremstyle{definition}
\newtheorem{definition}{Definition}

\theoremstyle{plain}
\newtheorem{theorem}{Theorem}
\newtheorem{lemma}{Lemma}
\newtheorem{corollary}{Corollary}

\newtheorem{task}{Task}
\newtheorem{result}{Result}

\begin{document}

\title{Device-independent PAC learning of quantum states}

\author{Maiyuren Srikumar}
\email{msri0669@uni.sydney.edu.au}
\affiliation{School of Physics, University of Sydney, Sydney, NSW 2006, Australia}
\affiliation{Sydney Quantum Academy, Sydney, NSW, Australia}

\author{Angela Karanjai}
\affiliation{School of Physics, University of Sydney, Sydney, NSW 2006, Australia}

\author{Stephen D. Bartlett}
\affiliation{School of Physics, University of Sydney, Sydney, NSW 2006, Australia}

\date{\today}

\begin{abstract}
Probably Approximately Correct (PAC) learning of quantum states provides a rigorous notion of learning an unknown quantum state from finitely many samples.
Existing approaches assume knowledge of the Hilbert space structure, making them inherently device-dependent. We establish information-theoretic bounds for PAC-learning quantum states in the device-independent setting.
Using the Cabello–Severini–Winter exclusivity-graph framework, we show that the sample complexity of device-independent PAC-learning is governed by graph-theoretic parameters encoding the measurement outcome structure. Specifically, quantum correlations require $\mathcal{O}(\vartheta(\mathcal{G}))$ samples, where $\vartheta(\mathcal{G})$ is the Lovasz number of the exclusivity graph that represents measurement outcomes as vertices and edges as outcomes that cannot occur simultaneously. 
Our results reveal connections between contextuality and state learnability, with implications for both quantum foundations -- where we find that richer contextual correlations characterised by the exclusivity graph demand more samples to achieve the same PAC guarantee -- and practical bounds where we have measurement data but device specifications are unknown.

\end{abstract}

\maketitle


\section{Introduction}

A fundamental task in quantum information theory is to learn a quantum state, describing an unknown preparation procedure, from measurement data, so as to predict the outcomes of future measurements on systems prepared in the same way. This is not merely a theoretical question but one with direct practical implications for quantum technologies, where we must validate quantum devices, characterise their outputs, and make reliable predictions about their behaviour. 

The standard approach is to perform \textit{quantum state tomography} (QST).  With QST, the measurement data from an informationally complete set of measurements performed on many identical copies is used to produce an estimate of the full density matrix of the unknown state accurate to within some error bound \cite{Nielsen_Chuang_2010}. In general, achieving a fixed estimation accuracy in QST requires a number of samples that scales exponentially with the system size.
Instead, rather than full reconstruction, the learning task can be simplified into one where we are required to reproduce the statistics obtained from a quantum state for a given set of observables with uniform guarantee. This is precisely the task of shadow tomography \cite{10.1145/3188745.3188802}, achieving sample requirements that grow only polylogarithmically with the number of target observables and system dimension. Huang \textit{et al.}~\cite{Huang_2020} subsequently demonstrated that the expectation values of a broad range of observables for a quantum state can be reproduced by using single-copy randomised measurements to create a classical representation, later refined to protocols that are simultaneously sample-, time- and few-copy-efficient \cite{PRXQuantum.6.010336}. Alongside these provably efficient methods, heuristic approaches have also constructed learned classical representations that distinguish classes of states and enable prediction of specific properties via classical machine learning \cite{Srikumar_2022}. 

A complementary learning-theoretic framework is Probably Approximately Correct (PAC) learning, introduced by Valiant \cite{10.1145/1968.1972} and later applied to the problem of learning an unknown quantum state by Aaronson \cite{doi:10.1098/rspa.2007.0113}. In contrast to quantum state tomography, PAC learning requires the learner to produce a hypothesis state that approximately reproduces the measurement statistics of an unknown state over a specified distribution of measurements, with high probability. This alternative notion of learning leads to the non-intuitive result where the sampling complexity to PAC-learn an $n$ qubit state was found to be linear in the number of qubits \cite{doi:10.1098/rspa.2007.0113}.
However, having a compact classical description (as is the case for $n$-qubit states) does not make learning easier, as even for states with polynomial-sized classical descriptions, such as those generated by polynomial-size circuits, efficient learning is believed to be intractable under standard cryptographic assumptions \cite{doi:10.1098/rspa.2007.0113}.
Furthermore, this bound is purely information-theoretic and says nothing about the computational cost of finding a hypothesis state.
Rocchetto \cite{10.48550/arxiv.1705.00345} gives an explicit PAC-learning algorithm for the subset of stabiliser states with polynomial time and sample complexity in the system size and accuracy parameters, with subsequent work extending efficient learning to states with few non-Clifford gates and to agnostic settings \cite{Grewal_2025, Grewal_2026}. Although this result may appear to be related to the efficient simulability of stabiliser states, efficient simulability of a subtheory does not in general guarantee efficient PAC-learnability \cite{yoganathan2019conditionclassicalsimulabilityimplies}. The distinction between simulability and learnability was further demonstrated with the example of Gaussian states that can be simulated efficiently but is NP-Hard to PAC-learn \cite{Bittel_2025}.

A key limitation of the existing literature is that PAC frameworks for learning quantum states have been developed in a \textit{device-dependent} setting. A framework is said to be \textit{device-independent} if its conclusions are derived purely from observed statistical data, without requiring any trust or assumptions about how the measurement or preparation devices operate internally \footnote{A canonical example of device-independence is the Bell test where the characterisation of correlations relies only on spacelike-separated inputs and outputs and the observed violation of a Bell inequality, not on any model of the devices}. Work in PAC learning of quantum states \cite{doi:10.1098/rspa.2007.0113, Aaronson_2019, 10.48550/arxiv.1705.00345, 10.22331/q-2022-02-02-640, anshu2023survey, Bittel_2025} have thus far assumed prior knowledge of the Hilbert space representation of the measurement operators and the underlying system dimension -- such as the number of qubits -- thereby framing the learning task within a known quantum realisation. This assumption ties the framework to a fixed physical description, making standard PAC learning of quantum states a device-dependent formulation. However, if one were to ask whether it is possible to PAC learn an unknown quantum state without access to the Hilbert space structure of the measurements or knowledge of the number of qubits, this would represent the most natural and general form of the PAC framework, where the learner must infer the predictive model directly from observed data with minimal information on the physical structure.

In this work, we present a device-independent framework for PAC learning of quantum states and obtain information theoretic bounds on the sampling complexity of PAC-learning in this device-independent regime. We specifically focus on PAC learning because, unlike QST, the objective is not full state reconstruction but reliable prediction of future measurement outcomes from finite observed data.

There are a few reasons why working within a device-independent framework is challenging, but the most significant is the difficulty of identifying correlations that constitute a quantum realisation. The most general way of characterising a quantum set of behaviours is through the Navascués–Pironio–Acín (NPA) hierarchy \cite{10.1103/physrevlett.98.010401,10.48550/arxiv.0803.4290}, which is able to certify a necessary condition of quantumness, but only in the infinite limit does it give a sufficient certification. It has further been showed that the set of quantum behaviours are not closed under tensor-products \cite{SLOFSTRA_2019}. The celebrated MIP*=RE result \cite{10.1145/3485628} demonstrates that there are correlations with infinite entanglement, further removing any possibility of identifying a device-independent characterisation of the set of quantum behaviours.

We show that the full machinery of characterising quantum correlations are not necessarily required to bound the sample complexity of device-independent PAC-learning of quantum states. We utilise the Cabello–Severini–Winter (CSW) exclusivity-graph framework~\cite{10.1103/physrevlett.112.040401}: measurement events are vertices of a graph
$\mathcal{G}$, exclusivity of measurement outcomes is encoded by edges, and contexts correspond to cliques. A behaviour is a probability assignment across all vertices normalised for each clique. In this setting it is possible to define noncontextual (classical) and quantum behaviours for any linear function of probabilities assigned to events. With this framework, we are able to provide PAC-learning guarantees in the device-independent regime. 

The structure of the paper is as follows. We begin by introducing the CSW framework and establishing the theoretical foundations necessary to formulate the device-independent PAC learning problem. We then present a method for constructing a hypothesis state from a given set of measurements, followed by a rigorous analysis of the error bounds and sample complexity in this regime, illustrated with concrete examples. Finally, we place our results within the broader literature and discuss their implications for quantum foundations. In particular, we make explicit how sample complexity diverges between noncontextual and quantum (contextual) theories within the same operational scenario, complementing recent large-scale experiments in which contextuality yields quantum–classical separations in bounded-resource tasks \cite{doi:10.1126/science.aec3042}.

\section{Background}

In this section, we develop the operational and graph-theoretic framework that underpins our formulation of device-independent PAC learning, culminating in a precise definition of the learning task.
The work of Cabello, Severini and Winter (CSW) \cite{10.1103/physrevlett.112.040401} enabled the identification of contextuality through graph theoretic properties. 
The CSW framework represents measurement events and their relations in terms of an \textit{exclusivity graph}, whose structure captures the empirical constraints that any theory's behaviour must respect.
Crucially, the construction of this graph is entirely theory-independent as it relies solely on the operational features of measurement statistics rather than on the Hilbert-space formalism of quantum theory. This makes the framework particularly suited to our purpose of formulating a device-independent PAC learning problem, where the goal is to infer probabilistic models from data without presupposing a specific physical theory.

The heart of the CSW framework is to define \textit{events}, for which different theories and states of the system assign probabilities. An event is defined operationally as an outcome (or a set of outcomes) to a particular choice of test (or set of tests) that is carried out on a system. The set of tests that can be jointly carried out is in general restricted, which mirrors the structure of quantum theory where not all measurements are compatible. More formally,
\begin{definition}[Event] 
An \textit{event} is a tuple $s := (o, T)$, where $T = \{t_1, ..., t_k\} \subset \mathcal{T}$ is a set of tests, and $o = \{o_1, ..., o_k\}$ with $o_i \in \mathcal{O}$ are their corresponding outcomes. We denote such an event as $o|T$ or, equivalently, $o_1, ..., o_k | t_1, ..., t_k$.
\end{definition}
We call a set of events a \textit{context} when they correspond to different outcomes of the same jointly performable set of tests. This set is then \textit{complete} if \textit{all} events associated with possible outcomes for these set of tests are included. In this work we assume the set of all possible events $\Lambda$ is composed of complete contexts. 

Two events $s_i=(\mathbf{o}^{(i)}\mid \mathbf{t}^{(i)})$ and $s_j=(\mathbf{o}^{(j)}\mid \mathbf{t}^{(j)})$
are \textit{exclusive} if they assign different outcomes to at least one common test, i.e.,
    $\exists\; a,b$ such that $ t^{(i)}_a=t^{(j)}_b$ and $o^{(i)}_a\neq o^{(j)}_b$.
In contrast, events $s_i$ and $s_j$ are \textit{equivalent} if they yield identical statistics for all preparations of the system, that is,
$\Pr(s_i|\rho) = \Pr(s_j|\rho) \quad \forall \rho$,
where $\rho$ denotes any valid preparation procedure.  (Here $\rho$ denotes any preparation procedure admitted by the operational theory under consideration; in quantum theory, this is a density operator $\rho$.
Preparations are used here only to define operational equivalence of events, i.e., equality of their statistics for all preparations; 
c.f.~Ref.~\cite{Spekkens_2005}.) This equivalence relation ensures that probability assignments remain consistent across overlapping contexts.

\begin{definition}[Orthogonal Events]
   Given an event $a|x$ denoted by $s$, we define the set of orthogonal events as,
   \begin{equation}
       {\perp}(s) := \{s'\in \Lambda : X(s')= x, O(s')\neq a \}
   \end{equation}
   where $X(s')$ picks out the test from event $s'$ and $O(s')$ the outcome. For a set of events $\mathcal{S}=\{s_i\}_{i=1}^N$ and a binary string $y\in \mathbb{Z}_2^N$, we define $\hat{\mathcal{S}}_y=\{\hat{s}^{(y_i)}_i\}_{i\in[N]}$, where
\begin{equation}
        \hat{s}^{(y_i)}_i := \begin{cases}
            s_i, & \text{if}\ y_i = 0,\\
            {\perp}(s'), & \text{if}\ y_i = 1.
        \end{cases}
\end{equation}
\end{definition}

Rather than invoking the Hilbert-space formalism to define \textit{compatibility}, the CSW framework defines it operationally.
Specifically, a set of events $\mathcal{S}=\{s_i\}$ is said to be compatible if the probability of observing any pair of mutually exclusive events within $\mathcal{S}$ vanishes, that is,
$\Pr(s_i \wedge s_j) = 0$ whenever $s_i$ and $s_j$ are exclusive.
In this sense, compatibility reflects an empirical constraint on co-occurrence rather than a structural assumption derived from the Hilbert space formalism. Hence this gives us the ability to employ the framework in formulating PAC learning for device-independent learning of quantum states.

\begin{definition}[Exclusivity Graph]
Given a collection of events $\mathcal{S} = \{s_i\}$, the \textit{exclusivity graph} $\mathcal{G}_\mathcal{S} = (V, E)$ is defined as follows:
(i) each vertex $v_i \in V$ corresponds to an event $s_i \in \mathcal{S}$ with equivalent events assigned the same vertex, and 
(ii) an edge $(v_i, v_j) \in E$ is drawn if and only if the corresponding events $s_i$ and $s_j$ are exclusive.
\end{definition}
This graph embeds the empirical exclusivity structure and we will use events and vertices interchangeably. Contexts of mutually exclusive events are clearly represented as a clique in the exclusivity graph.
The assignment of probabilities to all possible events $\Lambda$ corresponds to an empirical model that fully defines the state of the system. 
\begin{definition}[State]
    Let $\Lambda$ be the set of all possible events with associated exclusivity graph $\mathcal{G}_\Lambda$. A \textit{state} $f$ is a function that assigns probabilities to all possible events, $f:\Lambda\rightarrow [0,1]$, such that the exclusivity constraints between events are satisfied, i.e., 
    \begin{equation}
        \sum_{s_i \in C} f(s_i) \leq 1, \quad \text{for all cliques } C \subseteq G,
    \end{equation}
    with equality for complete contexts. Let the set of all possible states be $\mathcal{F}$.
\end{definition} 
\noindent It follows that for all $f\in \mathcal{F}$, the orthogonal set of events ${\perp}(s)\subset\Lambda$ has the property,
    \begin{equation}\label{eq:ortho_events_bound}
        f(s) + \sum_{s'\in{\perp}(s)} f(s') = 1.
    \end{equation}
For simplicity, we also use the following notation, $f(\mathcal{S}):=\sum_{s'\in\mathcal{S}} f(s')$.

Crucially, not all states -- for a given space of events -- can be described by a quantum state and there exist correlations beyond what can be described by quantum theory \cite{PopescuRohrlich1994, BarrettEtAl2005}. The class of \textit{quantum states}, $\mathcal{F}_Q(\Lambda)$, are specifically of the form,
\begin{equation}
    \mathcal{F}_{\mathrm{Q}}\ni f_\rho (s) = \mathrm{Tr}[\rho \pi_s ] 
\end{equation}
where $\pi_s\in\mathcal{L}(\mathcal{H})$ is the projector associated with the event $s$ and $\rho\in\mathcal{V}_\mathrm{Q}=\mathcal{L}(\mathcal{H})$ is some density operator on a Hilbert space $\mathcal{H}$. We also define the set 
$\mathcal{F}_{\mathrm{A}}$ of \textit{arbitrary correlations}, 
obtained by relaxing the no-signalling constraint required in quantum theory. See Appendix \ref{app:intro_csw} for further discussion.

By treating the exclusivity graph as the domain on which states -- described by probability assignments -- are learned, we obtain a rigorous framework for analysing PAC learnability in a device-independent setting. We describe the problem through the following learning task: 
\begin{task}[PAC learning of quantum behaviours]\label{task:main}
    Let $f^\star \in \mathcal{F}_Q(\Lambda)$ denote the unknown target state. The learner is provided with a labelled training set $\mathcal{Y} = \{(s_i, f^\star(s_i))\}_{i \in [m]}$,
where each sample $s_i \sim \mathcal{D}$ is drawn independently from an unknown distribution $\mathcal{D}$ with support $\Lambda_\mathcal{D} := \mathrm{supp}(\mathcal{D})$ and $X(s')\neq X(s''), \forall s', s''\in \Lambda$. The objective is to find a hypothesis $\sigma \in \mathcal{F}_Q(\Lambda)$ such that,
\begin{equation}
    \Pr_{s' \sim \mathcal{D}}\!\left[\Big| f^\star(s') - \sigma(s') \Big| > \gamma \right] \leq \epsilon,
\end{equation}
where $\gamma > 0$ quantifies the allowed approximation error and $\epsilon > 0$ bounds the probability of deviation.
\end{task}

\section{Results}

In this section, we begin by formulating the PAC learning problem (Task \ref{task:main}) as a constrained quadratic program and, under suitable assumptions, derive a closed-form expression for a potential hypothesis state. We then quantify how far such hypotheses may lie from the set of quantum-realisable correlations and show that this deviation vanishes with high probability as the sample size increases. Building on this result, we establish generalisation guarantees using Rademacher complexity, leading to explicit bounds on the generalisation gap and corresponding PAC-learning guarantees. 
We subsequently provide a distribution-independent sample complexity bound governed by the Lovasz number of the underlying exclusivity graph, which captures the effective complexity of the hypothesis class. Finally, we illustrate the implications of these bounds through canonical examples from non-locality and contextuality. Technical proofs are deferred to the Appendix.

\subsection{Constructing a suitable hypothesis state}

We first formulate the optimal hypothesis state as the solution to a convex semidefinite program. More specifically, we construct a hypothesis that minimises the $L2$-error against the training data with regularisation, while satisfying constraints determined by the exclusivity graph. Hence given training data of the form, $\mathcal{Y}=\{(s_i, f(s_i))\}_{i=1}^N$, we solve the following constrained quadratic problem,
\begin{align}
    \min_{\beta\in [0,1]^{L}}&|| y - X\beta||_2^2 + \lambda ||\beta||^2_2 \label{eq:hypo_quad_prob}\\
    \text{s.t., }& \sum_{i\in C}\beta_i \leq 1, 
     \forall\ C\in\mathcal{C}, \nonumber \\ 
    & 0\leq\beta_i\leq 1 \nonumber
\end{align}
\noindent where $X\in \mathbb{Z}_2^{N\times L}$ is the \textit{one-hot encoding} \footnote{In one-hot encoding, each event is encoded as a binary vector of length $L$ with a single $1$ at the index of its category. Hence $X^\top X = \mathrm{diag}(n_1, \dots, n_L)$, where $n_j$ is the number of events in category $j$.} of the $N$ events into rows, such that $s_i\in \mathcal{Y} \mapsto x_i = [\delta_{i,j}]_{j=1, ..., L}$, $y=(f(s_1), ..., f(s_N))^\top$ is the vector associated with the outcome probabilities, $\lambda>0$ is the regularisation parameter \footnote{Note that the regularisation term $\lambda ||\beta||^2_2$ plays two critical roles in optimisation. Without this term, the feasible region defined by the clique-sum constraints is a polytope whose optimal solutions lie at its vertices, corresponding to discrete or near-binary assignments analogous to the fractional independence number. The inclusion of the quadratic regulariser, (i) makes the objective strongly convex, ensuring a unique solution, and (ii) penalises large $\beta$ values pulling the solution toward the centre of the feasible set, rather than at the extreme vertices. The latter is a common strategy to reduce \textit{overfitting} in machine learning literature \cite{10.1007/s00362-019-01124-9}. }, and the hypothesis is given by $\sigma:\Lambda\rightarrow [0,1]$ such that $\sigma (s_i) := \beta_i, \forall i = 1,..., L$.

The constraints in Eq.~\eqref{eq:hypo_quad_prob} do not fully characterise the set of all quantum correlations. In fact, there are correlations such as those highlighted by the PR-box \cite{PopescuRohrlich1994, 10.1038/nphys2916} that are stronger than those realisable in quantum theory, and furthermore there are correlations that do not satisfy the no-signalling principle. As such, the optimisation problem in Eq.~\eqref{eq:hypo_quad_prob} may admit solutions that are  inconsistent with quantum mechanics.

To require $\sigma\in\mathcal{F}_Q$ is a much more difficult constraint to satisfy. Membership in the quantum set does not admit a finite characterisation by linear inequalities, and is instead described implicitly via the existence of a Hilbert space, a quantum state, and a collection of measurement operators reproducing the observed statistics. Enforcing this structure leads to an infinite hierarchy of semidefinite constraints, such as the Navascues–Pironio–Acin (NPA) hierarchy \cite{10.48550/arxiv.0803.4290}, and this renders the problem substantially more computationally demanding.  Nonetheless, we can use Eq.~\eqref{eq:hypo_quad_prob} to assist in deriving bounds, and this is the approach we take.

The problem in Eq.~\eqref{eq:hypo_quad_prob} is the most general case and must be solved numerically, for example with active-set \cite{goldfarb1983numerically} or interior-point methods \cite{boyd2004convex}, since it admits no closed-form solution. The difficulty is that the active constraints at the optimum are not known a priori. Once they are known, the problem reduces to a single linear system, which motivates the following case.

We consider the specific scenario where we have equality constraints $\sum_{i\in C}\beta_i = 1, \forall\ C\in\mathcal{C},$ for all contexts in $\mathcal{G}_\Lambda$. This will enable a closed-form expression of the hypothesis state. First, the linear equality constraints can be written as $A\beta = 1$ where $A\in \mathbb{Z}_2^{m\times L}$ selects the events in each context such that $ A_{j,i} = 1 $ if $ i \in C_j $ and $ A_{j,i} = 0 $ otherwise. We now express the hypothesis state in the following: 
\begin{result}\label{result:reg_hypo_state}
    Given a set of training data $\{(s_i, f^\star(s_i))\}_{i=1}^N$ from unknown state $f$, where $s_i\sim \mathcal{D}$ over finite support $\Lambda=\mathrm{supp}(\mathcal{D})$, and compatibility information embedded in $A\in \mathbb{Z}_2^{m\times L}$ such that $Af=\mathbf{1}_L$ for any state $f$, the hypothesis state that minimises the mean-squared error and satisfies the exclusivity constraints between events is given by, 
    \begin{equation}\label{eq:hypothesis_explicit}
        \sigma(s_i) = \frac{1}{n_i + \lambda}\Bigl(g_i - \sum_{j:A_{ji}=1} \mu_j^\star \Bigr)
    \end{equation}
    where $\mu^\star_j := [(AQ^{-1}A^\top)^{-1}(AQ^{-1}g - \mathbf{1}_L )]_j$, $ Q := X^\top X + \lambda I_L $, $g_i:=\sum_{j:X_{ji}=1}y_j$ is the aggregation of probabilities sampled for each event, $n\in \mathbb{N}^L$ counts the number of measurements for each of the $L$ events, and $\lambda>0$ is the regularisation parameter to enable a unique solution. 
\end{result}
\begin{proof}
    The proof of Result \ref{result:reg_hypo_state} is presented in Appendix \ref{app:constr_hypo_state}.
\end{proof}
The hypothesis state $\sigma(s_i)$ of Eq.~\eqref{eq:hypothesis_explicit} has the interpretation as a constrained ridge estimator obtained from the unconstrained ridge solution $\frac{1}{n_i+\lambda}g_i$ and then subtracting the minimal correction that enforces the equality constraints. However, recall that this hypothesis does not lie within $\mathcal{F}_\mathrm{Q}$. Hence, we supply the following result that highlights that the distance from which the hypothesis state is with respect to a realisable quantum state: 
\begin{lemma}\label{lemma:bounding_hypo_from_quantum}
    Let there be an orthogonal representation $\{\Pi_s\}_{s\in S}$ by projectors on $\mathbb{C}^d$ with $\Pi_u\Pi_v=0$ whenever $\{u,v\}\in E(\mathcal{G})$ and density matrix $\rho^\star$ that realises $f^\star$, i.e. $f^\star(s) = \Tr (\rho^\star\Pi_s)$. Given training data $S=\{(s_i, f^\star(s_i))\}_{i=1}^N$, for any hypothesis $\sigma$ that minimises $\frac{1}{N}\sum_{i=1}^N |\sigma(s_i)-f^\star(s_i)|=0$, then for any $\gamma>0$,
    \begin{align}
    \Pr_{s\sim \mathcal{D}} \Big[\mathrm{dist}\!\bigl(\sigma,\mathcal{F}_Q\bigr)>\gamma\,\Big]
    &\leq 2\exp\!\left(-\frac{N}{2}\Big(\varepsilon-\frac{2}{\sqrt{N}}\Big)^2\right)\\
    &\leq
    2\,\exp\!\left(-\frac{N\,\varepsilon^2}{8}\right)\quad\text{whenever }N\ge \frac{16}{\varepsilon^2},
    \end{align}
    where $\mathrm{dist}(\sigma, \mathcal{F}) := \inf_{h\in\mathcal{F}}{R}(h,\sigma)$ describes the distance of the hypothesis from the region of quantum realisable states.  
\end{lemma}
\begin{proof}
    Proof is given in Appendix \ref{app:dist_betw_opt_qua_real}.
\end{proof}
This Lemma demonstrates that the hypothesis state in Result \ref{result:reg_hypo_state}, which has zero training error, is $\epsilon$-close to a quantum realisable state with probability that decreases exponentially in $N$. Note that the bound simply depends on the complexity of the quantum class $\mathcal{F}_Q$ and not on $\mathcal{F}_A$. The complexity of the quantum class is later employed to define a tighter bound on the error of a hypothesis that acknowledges the specific constraints and contextuality present.

\subsection{Bounding error and Sample Complexity of PAC-learning}

While we have presented a method in which to generate a hypothesis state given a set of sampled data, the error in its generalisation to previously unseen events is an important criteria to understand the sampling complexity required for PAC-learnability. We employ two tools to tackle this problem: the Rademacher complexity and the \textit{fat-shattering dimension} \cite{BARTLETT1998174} of the hypothesis space. The former provides tighter, distribution-specific generalisation bounds, while the latter provides a looser bounds but is distribution independent.  

Given a set of prior measurement results, $\mathcal{Y}=\{(s_i, f^\star(s_i))\}_{i=1}^N$, we first define the loss function associated with an arbitrary state and its error with respect to the output of the unknown state. More precisely, we define the class of functions $\mathscr{L}_\mathcal{F} = \{\ell_h\in \mathbb{R}^{\Lambda}|h\in\mathcal{F}\}$ such that $\ell_h(s_i) = (h(s_i)-f^\star(s_i))^2$ which carries information about the outputs of the unknown state $f^\star$ and indicates its square loss against an arbitrary state $h\in \mathcal{F}$. We can now bound, what is known as the \textit{generalisation gap},
\begin{theorem}\label{theorem:gen_gap_bound}
    Let $S=\{s_1, ..., s_N\}$ be drawn i.i.d. from a fixed distribution $\mathcal{D}$ such that $X(s')\neq X(s''), \forall s', s''\in \mathcal{S}$. For a class of bounded real-valued functions $\mathscr{L}\subseteq [a, b]^{\Lambda}$, for every function $\ell\in\mathscr{L}$ with probability greater than $1-\delta$,
    \begin{align}
        \mathbb{E}_{\mathcal{D}} [\ell(s)] - \widehat{\mathbb{E}}_S[\ell(s)] &\leq \frac{8}{N} \mathbb{E}_{\sigma\in \mathbb{Z}_2^N}\left[\vartheta( \mathcal{G}_{\hat{S}_\sigma})\right] + 3\sqrt{\frac{\ln{2/\delta}}{N}} \label{eq:rad_bound}\\ &\leq \frac{8\,\vartheta( \mathcal{G}_{\widetilde{S}})}{N} + 3\sqrt{\frac{\ln{2/\delta}}{N}}
    \end{align}
    where $\mathcal{G}_{S_\sigma}$ is the exclusivity graph associated with the orthogonally indexed $S$, $\widetilde{S}:=\cup_{\sigma\in \mathbb{Z}_2^N} \hat S_\sigma$ and $\widehat{\mathbb{E}}_S[\ell(s)] = 1/|S|\sum_{s_i\in S}\ell(s_i)$ is the empirical loss.
\end{theorem}
\begin{proof}
    Proof is given in Appendix \ref{app:distr_dep_gen_bound}.
\end{proof}
This Theorem shows that $\widetilde{\mathcal{O}}\left({\vartheta( \mathcal{G})}\right)$ samples are required to reduce the generalisation gap.
Note that while for $N>>\mathbb{E}_\sigma\left[\vartheta( \mathcal{G}_{\hat{S}_\sigma})\right]$ the second term in \eqref{eq:rad_bound} dominates, this is not the regime we are interested in. 
In Appendix \ref{app:distr_dep_gen_bound} we show that the expectation across orthogonal events is bounded, $\mathbb{E}_\sigma\left[\vartheta( \mathcal{G}_{\hat{S}_\sigma})\right] \leq \sqrt{k}+k/2$. This employs the complexity bound of quantum functions stated in previous works \cite{10.1038/s41467-021-22539-9} to limit the tighter bound found here. Finally, note that, as expected in the device-independent setting, Theorem \ref{theorem:gen_gap_bound} applies for mixed states as well as pure states, and this arises as a result of the Rademacher complexity of these sets of states being identical (see Lemma \ref{lemma:convex_hull} Appendix for further details). 

Since every state can be described by stating the probabilities for each event, $h(s') = x_{s'}\beta$, assuming there are no correlations between events gives the weakest bound on the generalisation gap, $\mathbb{E}_{\mathcal{D}} [\ell(s)] - \hat{\mathbb{E}}_S[\ell(s)] \leq \mathcal{O}\left(\frac{L}{k}\right)$. This bound can be improved to $\mathcal{O}\left(\frac{m}{k}\right)$ given that $m$ exclusivity constraints are given. Further tightening on this bound requires understanding the interplay of events from different contexts. This is exactly described by the Lovasz number in the form expressed in Theorem \ref{theorem:gen_gap_bound}.

The generalisation gap can be recast as a PAC guarantee for the hypothesis constructed. Since $\sigma$ has zero empirical loss on the training set, $\widehat{\mathbb{E}}_S[\ell(s)] =0$, the expected loss equals the generalisation gap. Translating Theorem \ref{theorem:gen_gap_bound} gives the following: for any $\gamma>0$,
\begin{equation}\label{eq:pac_rad_bound}
    \Pr_{s' \sim \mathcal{D}}\!\left[\Big| f^\star(s') - \sigma(s') \Big|^2 > \gamma \right] \leq \exp\left(-\frac{N}{9}\left[\gamma - \frac{8\, \vartheta(\mathcal{G}_{\widetilde{S}}) }{N}\right]^2\right)
\end{equation}

Though it is clear that a greater number of samples will reduce the probability of error in \eqref{eq:pac_rad_bound}, the number of samples required is still dependent on the empirically sampled $\vartheta( \mathcal{G}_{\widetilde{S}})$ (and empirical loss $\widehat{\mathbb{E}}_S[\ell(s)]$ for general hypotheses). While this is tight, we are also interested in a general bound on the number of samples required to PAC learn a quantum state that is distribution-independent. In other words, we want to understand how many samples would be required to PAC learn a quantum state given only the exclusivity constraints between events.
We show this with the following result:

\begin{theorem}\label{theorem:main}
    Suppose that $N$ events $\mathcal{S}=\{s_1, ..., s_N\}$ are sampled independently from probability measure $\mathcal{D}$ with known $\Lambda_\mathcal{D}:=\mathrm{supp}(\mathcal{D})$ such that  $X(s')\neq X(s''), \forall s', s''\in \Lambda_\mathcal{D}$ and measured on unknown quantum state $f^\star:\Lambda \rightarrow[0,1]$, with training data $\mathcal{Y}=\{(s_i, f^\star(s_i))\}_{i=1}^N$. For fixed error parameters $\epsilon, \gamma > 0$, $\eta\geq0$, where $\gamma\epsilon\geq 7\eta$, any hypothesis state $\sigma\in \mathcal{F}_Q$ that satisfies $|\sigma(s)-f^\star(s)|\leq \eta, \forall s\in \mathcal{S}$, has constant $K>0$ such that, 
    \begin{equation}
        \Pr_{s\sim \mathcal{D}}\left( \vert \sigma(s) - f^\star(s) \vert > \gamma  \right) \leq \epsilon
    \end{equation}
    with probability greater than $1-\delta$, given that, 
    \begin{equation}\label{eq:main_sample_bound}
        N \geq \frac{K}{\gamma^2 \epsilon^2} \left(   \vartheta(\mathcal{G}_{\Lambda_\mathcal{D}})\log^2\frac{1}{\gamma \epsilon} + \frac{1}{2}\log \frac{1}{\delta}\right) = \mathcal{O}\left(\frac{\vartheta\left(\mathcal{G}_{\Lambda_\mathcal{D}}\right)}{\gamma^2 \epsilon^2}\right)
    \end{equation}
    where $\vartheta(\mathcal{G}_\Lambda)$ is the Lovasz number of the exclusivity graph $\mathcal{G}_{\Lambda}$.
\end{theorem}
\begin{proof}
    The proof is presented in Appendix \ref{app:fat_section}.
\end{proof}
This Theorem shows that the sample complexity required for the existence of an algorithm, that can find a hypothesis satisfying the PAC condition, grows with the Lovasz number of the exclusivity graph across all possible events. It is important here to note that this is a bound on the information theoretic value of samples to obtain a suitable hypothesis. The existence of an \textit{efficient} algorithm to obtain such a hypothesis is not guaranteed. 

The hypothesis in \eqref{eq:hypothesis_explicit} satisfies $\gamma\epsilon\geq 7\eta$ for all $\gamma,\epsilon>0$ with $\eta=0$, as the model simply returns probabilities of previously seen data. This is in the spirit of an interpolating hypothesis class, where the learner exactly fits the observed outcomes and generalisation arises purely from exclusivity constraints rather than explicit regularisation or averaging over hypotheses.
The Lovasz number $\vartheta(\mathcal{G}_{\Lambda_\mathcal{D}})$ quantifies the effective dimension of the hypothesis class that is realisable with quantum correlations. Highly exclusive events admit fewer consistent extensions and therefore require fewer samples to generalise, whereas dense compatibility structures lead to larger $\vartheta$ and correspondingly higher sample complexity. 

We now compare how the physical theory describing the state (quantum vs. noncontextual vs. no-signalling) changes the intrinsic sample complexity with the following corollaries proven in Appendix \ref{app:fat_section}. 
\begin{corollary}\label{corollary:noncontextual}
    Assume the setting of Theorem \ref{theorem:main} but instead let the measurement statistics of the unknown state $f_{NC}^\star:\Lambda \rightarrow[0,1]$ be described by some noncontextual theory. The PAC guarantee then holds with sample complexity 
    \begin{equation}
    N_{\mathrm{NC}} \geq \mathcal{O}\left({\alpha\left(\mathcal{G}_{\Lambda_\mathcal{D}}\right)}/{\gamma^2 \epsilon^2}\right),
    \end{equation}
    where $\alpha(\mathcal{G}_{\Lambda_\mathcal{D}})$ is the independence number of the exclusivity graph $\mathcal{G}_{\Lambda_\mathcal{D}}$.
\end{corollary}

\begin{corollary}\label{corollary:nosignalling}
Assume the setting of Theorem \ref{theorem:main}, but suppose the unknown measurement statistics
$f^\star_{\mathrm{G}}:\Lambda\to[0,1]$ arise from a general no-signalling probabilistic theory satisfying
the exclusivity principle. The PAC guarantee then holds with sample complexity
\begin{equation}
N_{\mathrm{G}} \;\ge\; \mathcal{O}\!\left({\alpha^\star\!\left(\mathcal{G}_{\Lambda_\mathcal{D}}\right)}/{\gamma^2\epsilon^2}\right),
\end{equation}
where $\alpha^\star(\mathcal{G}_{\Lambda_\mathcal{D}})$ denotes the corresponding \textit{fractional packing number} of the exclusivity graph $\mathcal{G}_{\Lambda_\mathcal{D}}$.
\end{corollary}

\begin{figure}
    \centering
\includegraphics[width=0.8\linewidth]{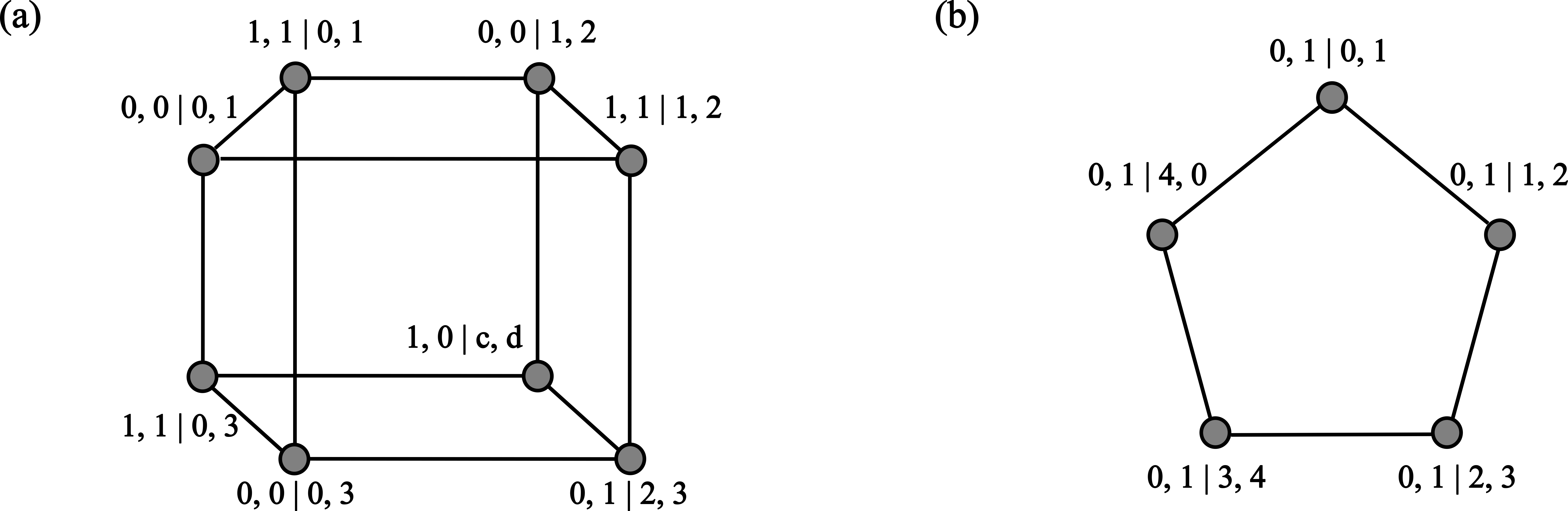}
    \caption{Each vertex is an event label of the form $(a,b\,|\,i,j)$, meaning that when the tests $i$ and $j$ are jointly selected, the corresponding outcomes $a,b\in\{0,1\}$ are obtained.
Since we are in the \emph{device-independent} setting, the test labels $i,j$ denote only black-box measurement choices together with their exclusivity structure, without assuming any Hilbert-space structure, or a particular physical implementation.
\textbf{(a)} The eight CHSH events $\{(a,b\,|\,i,i+1\bmod 4)\}_{a,b,i}$ with $i\in\{0,1,2,3\}$ and the parity constraint $a=b$ for $i\neq 2$ and $a\neq b$ for $i=2$.
\textbf{(b)} The $n$-cycle family (illustrated here for $n=5$): vertices are the events $(0,1\,|\,i,i{+}1 \bmod n)$ for $i=0,\ldots,n-1$, forming a cycle.
In both panels, an edge indicates that the two corresponding vertices represent events that cannot occur simultaneously and are exclusive.}
    \label{fig:examples}
\end{figure}

\subsection{Examples}

To see the implications of Theorem \ref{theorem:main} in concrete examples, we now consider two families of exclusivity scenarios that arise in device-independent nonlocality and contextuality. Our essential point is that, for the purposes of our PAC learning bound, we do not need to commit to a particular implementation in terms of measurements, Hilbert space dimension, or a detailed operational description of the experiment. Instead, we work at the level of events and their exclusivity relations. Concretely, in each example we specify (i) the support $\Lambda_{\mathcal{D}} := \mathrm{supp}(\mathcal{D})$ of the events distribution, and (ii) the corresponding exclusivity graph $\mathcal{G}_{\Lambda_{\mathcal{D}}}$ whose vertices are the events in $\Lambda_{\mathcal{D}}$ and whose edges connect pairs of events that cannot occur simultaneously. Once $\mathcal{G}_{\Lambda_{\mathcal{D}}}$ is fixed, the relevant graph parameter controlling the sample complexity in Theorem \ref{theorem:main} is the Lovasz number $\vartheta(\mathcal{G}_{\Lambda_{\mathcal{D}}})$. 

\subsubsection{The CSHS Scenario}

We begin with the canonical device-independent nonlocality test: the Bell test, and in particular the CHSH experiment \cite{PhysicsPhysiqueFizika.1.195,PhysRevLett.23.880}. A convenient way to view CHSH within the exclusivity-graph framework is via a distinguished set of eight events that capture the relevant correlations. In Refs.~\cite{10.1007/s10701-010-9433-3,10.1103/physrevlett.112.040401} it is shown that the CHSH experiment can be represented by taking the probabilities of the $8$ events,
    \begin{equation*}
        \Lambda_\mathcal{D} := \{ (a,b|i,i+1)\}_{a,b,i},
    \end{equation*}
    where $i=0,1,2,3$ labels the four tests, $i+1$ is taken modulo $4$, and $a,b\in\{0,1\}$ satisfy the parity condition $a=b$ if $i\neq 2$ and $a\neq b$ if $i=2$. The induced exclusivity graph on these events is illustrated in Figure \ref{fig:examples}a. Importantly, this graph has a known Lov\'asz number, namely $\vartheta(\mathcal{G}_{\Lambda_\mathcal{D}})=2+\sqrt{2}$. Applying Theorem \ref{theorem:main}, we obtain that in any scenario where the support is restricted to the above events, PAC learning an arbitrary quantum state requires,
    \begin{equation*}        N_{\mathrm{CSHS}} \geq \mathcal{O}\!\left(\frac{2+\sqrt{2}}{\gamma^2 \epsilon^2}\right)
    \end{equation*}
    samples.

    If we able to perform $n$ simultaneous measurements settings on an unknown system, the corresponding exclusivity graph becomes the strong product $\mathcal{G}^{\boxtimes n}$. Since the Lovasz number is multiplicative under strong products, we have $\vartheta(\mathcal{G}^{\boxtimes n}) = (2+\sqrt{2})^n$.
    Therefore, the bound from Theorem \ref{theorem:main} immediately yields an exponential growth of the sample complexity with the number of copies:
    \begin{equation*}
N_{\mathrm{CSHS}^n} \geq \mathcal{O}\left(\frac{(2+\sqrt{2})^n}{\gamma^2 \epsilon^2}\right).
    \end{equation*}

\subsubsection{The n-cycle Scenario}

A second widely studied family consists of cycle exclusivity graphs, which arise naturally in contextuality experiments. The prototypical example is the Klyachko--Can--Binicioglu--Shumovsky (KCBS) scenario \cite{10.1103/physrevlett.101.020403}, which corresponds to the $5$-cycle. More generally, the $n$-cycle scenario is captured by the event set
    \begin{equation*}
        \Lambda_\mathcal{D} := \{ (0,1|i,i+1 \mod  n)\}_{i=0,\ldots,n-1},
    \end{equation*}
    depicted in Figure \ref{fig:examples}b. The corresponding exclusivity graph is the cycle graph on $n$ vertices, so that $\vartheta(\mathcal{G}_{\Lambda_\mathcal{D}})$ is known in closed form (and can be expressed in terms of the geometry of the cycle). Substituting the Lov\'asz number for the $n$-cycle into Theorem \ref{theorem:main} yields that PAC learning a quantum state under this support requires
    \begin{equation*}
    N_{\mathrm{cycle}_n} \geq
        \mathcal{O}\left(\frac{1}{\gamma^2 \epsilon^2}\cdot\frac{n \cos\left(\frac{\pi}{n}\right)}{1 + \cos\left(\frac{\pi}{n}\right)}\right)
    \end{equation*}
    samples. In particular, for large $n$ this expression approaches a linear scaling in the size of the cycle, limiting towards $\mathcal{O}\left(\frac{n/2}{\gamma^2 \epsilon^2}\right)$.

\section{Discussion}

In this work we have established information-theoretic bounds on the sample complexity of PAC-learning quantum states in the device-independent regime, where neither the Hilbert space structure of measurements nor the underlying system dimension are known to the learner. By leveraging the CSW exclusivity-graph framework, we showed that for an unknown quantum system the sample complexity scales with the Lovasz number $\vartheta(\mathcal{G})$ of the exclusivity graph associated with the scenario, while noncontextual behaviours require samples scaling only with the independence number $\alpha(\mathcal{G})$. This separation quantifies the cost of contextuality, i.e. having richer quantum correlations comes at the expense of increased sample requirements to achieve the same PAC guarantee.
Beyond overall sample complexity, we also bounded the generalisation error of a hypothesis state and showed that it is governed by the same graph parameter $\vartheta(\mathcal{G})$, further strengthening the operational interpretation of the Lovasz number as a complexity measure for device-independent learning of quantum states. Furthermore, in this setting we formulated the construction of an optimal hypothesis as a convex semidefinite program, giving a practical method to construct hypotheses states from empirical statistics. 
These  results together provide a device-independent counterpart to existing PAC-learning frameworks and reveal fundamental connections between graph-theoretic properties, contextuality, and learnability.
While our bounds are necessarily worst-case over all quantum realisations compatible with a given exclusivity structure, they establish that device-independent PAC-learning is information-theoretically feasible, with sample complexity determined by the operational constraints rather than presumed physical models.

With this summary, we now consider several implications of our results:

\textit{Operational Motivation} --- A central motivation for the learning task considered in this work is that, in many operational settings one has access only to input-output statistics of a device and not to the inner workings of the device. An experimenter may only be able to request specific measurement configurations and estimate the probability of particular outcomes.
However, rather than choosing a context and reading out all outcomes, one can view the interaction as a query process over events, i.e. fine-grained outcomes over specified measurement contexts. On each round, a query $s\sim\mathcal{D}$ is drawn (e.g., by a referee, protocol, or some application that requests a particular probability), the device is measured under the context implicit in $s$, and returns the associated probability $f^\star(s)$. Doing this many times we therefore obtain a training set of queried events and their probabilities. The practical objective is then not full device characterisation, but a predictor that generalises to the next query drawn from the same distribution.
Crucially, this need not rely on knowing the Hilbert-space dimension of the underlying system. In device-independent experiments, the internal implementation is explicitly treated as unknown. For example, in a laboratory setting the effective dimension can be large, or drifting due to coupling to the environment. In the cloud computing setting, a user may have no visibility into compilation, or hardware changes that alter the effective dimension of the system. Assuming a fixed dimension in these cases is misleading as the relevant object is the observable statistics, together with the structural constraints of the measurements and the theory describing the unknown state's statistics.

\textit{Sample Complexity and Worst-Case Guarantees} --- In this work we have shown that, even in such a device-independent setting, it is possible to quantify the samples sufficient to PAC-learn a quantum state. Specifically, we show that the sample complexity scales with the Lovasz number of the exclusivity graph. However, from the CHSH example, we saw that the sample complexity is exponential with the number of Bell type measurement settings.  This exponential scaling appears to contradict Aaronson's result that a sample complexity linear in the qubit number is sufficient \cite{doi:10.1098/rspa.2007.0113}.  At the very least, it demonstrates a lack of tightness in our result. This is not a contradiction, however, since the same exclusivity graph may arise from quantum realisations of arbitrarily large dimension (i.e., for any $n \to \infty$ qubit system), and our analysis therefore necessarily yields a worst-case bound on the sampling complexity over all such realisations.
Consequently, the result should be viewed as a sufficient bound that may be loose for structured families of states and measurements -- Aaronson’s setting being one such family where the additional structure is the specified qubit number of the unknown system.

\textit{Contextuality and Sample Complexity Separations} --- The results also have implications on the extra samples required from assuming the behaviour of the unknown target state is governed by quantum as opposed to noncontextual classical statistics. In Corollary \ref{corollary:noncontextual} we see that the sample complexity is governed by the independence number of the exclusivity graph instead of the Lovasz number. Therefore, we observe an increase in the samples required when contextuality is present as opposed to when it is not. 
The fact that the quantum sample complexity is governed by the Lovasz number rather than the independence number is conceptually expected. Noncontextual (classical) behaviours form a convex subset of quantum behaviours, and quantum behaviours in turn form a subset of the full set of admissible contextual behaviours for a given scenario. Therefore with $\alpha(G)\leq \vartheta(G)$, contextuality with its access to behaviours outside the noncontextual polytope, enlarges the admissible set of behaviours the unknown system may take, thereby increasing the worst-case complexity parameter that controls our PAC bound for the number of samples required.
Moreover, if one further relaxes the physical assumptions to allow the most general admissible contextual behaviours consistent with the relevant operational constraints, Corollary \ref{corollary:nosignalling} shows that the governing graph parameter becomes the fractional packing number $\alpha^\star(G)$. Consequently, moving to the general contextual (e.g., no-signalling and exclusivity-admissible) case enlarges the feasible set of behaviours, and the corresponding worst-case sample complexity in our PAC guarantee can only increase.

\textit{Examples and Typical Scaling} --- There are many examples where the independence number and Lovasz number have a gap. 
It is known that for a symplectic graph $sp(2m, \mathbb{F}_2)$ the independence number is $2m+1$ \cite{10.1007/bf01261326}, while the Lovasz number is $2^m + 1$ -- see Lemma 1 and Theorem 4 of \cite{10.48550/arxiv.1009.1195}. Therefore the sampling requirements would be exponentially separated between assuming noncontextual and quantum correlations.  
For odd cycles, $C_{2k+1}$, that we saw earlier, one has $\alpha(C_{2k+1})=k$ while $\vartheta(C_{2k+1})=\frac{(2k+1)\cos(\pi/(2k+1))}{1+\cos(\pi/(2k+1))}>k$, exhibiting a contextuality gap. These scenarios which exhibit a PAC learning gap emphasise that contextuality is a resource enabling a richer class of behaviours. 

\textit{The Unstructured Case} --- Finally, it is instructive to ask what scaling should be expected in the absence of any special structure in the exclusivity constraints.
If the exclusivity graph $\mathcal{G}$ (on $V=|\Lambda_{\mathcal{D}}|$ events) is drawn at random this yields a quantum sample complexity scaling of order $\mathcal{O}\left(\sqrt{V}/(\gamma^2\epsilon^2)\right)$. See Appendix \ref{app:random} for derivation. By contrast, general contextual correlations have a complexity of $\mathcal{O}\left(V/(\gamma^2\epsilon^2)\right)$. Thus, random scenarios can exhibit a polynomial separation (w.r.t. the number of events in the support) between quantum and general contextual behaviours for PAC learning.

There are several directions for future research. For example, improving the tightness of our bounds for structured families of states and measurements, handling sequential or adaptive measurement strategies, and exploring efficient methods to construct hypothesis states from device-independent data.

\textit{Acknowledgements -- }This work is supported by the Australian Research Council via Discovery Project number DP220101771.

\bibliography{My_Library.bib}

\appendix

\section{Detailed Introduction to the CSW Formulation}\label{app:intro_csw}

In the main text we described the notion of events, contexts and their associated exclusivity graph. Here we explain why such framework enables, not only the characterisation of quantum correlations, but also noncontextual correlations and correlations beyond those realisable in quantum theory. 

Quantum theory admits the functional form 
$\mathcal{F}_{\mathrm{Q}} \ni f_\rho (s) = \mathrm{Tr}[\rho \pi_s ]$, 
where $\pi_s$ denotes the projector associated with the event $s$, 
and $\rho \in \mathcal{V}_{\mathrm{Q}} = \mathcal{L}(\mathcal{H})$ 
is a density operator. Within this framework, the subset of 
\textit{noncontextual correlations} $\mathcal{F}_{\mathrm{NC}}$ corresponds to 
classical probabilistic mixtures of deterministic $\{0,1\}$ assignments to all events. 
These correlations are representable by convex combinations of states 
that admit a noncontextual hidden-variable model. 

Beyond the quantum set $\mathcal{F}_{\mathrm{Q}}$, one may consider a larger class of 
\textit{generalised no-signalling correlations} $\mathcal{F}_{\mathrm{G}}$, 
encompassing all probabilistic models that satisfy the no-signalling constraints. 
This class strictly contains the quantum set and includes extremal correlations 
such as the Popescu--Rohrlich (PR) boxes \cite{PopescuRohrlich1994, 10.1038/nphys2916}, which achieve algebraic violations of Bell-type inequalities while remaining consistent with the no-signalling principle. The existence of such beyond-quantum correlations highlights the existence of a broader region of physically admissible non-signalling theories. 

For completeness, one may also define the set 
$\mathcal{F}_{\mathrm{A}}$ of \textit{arbitrary correlations}, 
obtained by relaxing the no-signalling constraint altogether. 
Functions of $\mathcal{F}_{\mathrm{A}}$ need not have any operational 
or causal interpretation and therefore extends beyond the physically meaningful set of correlations. 
These classes of correlations satisfy the strict inclusion hierarchy
\[
\mathcal{F}_{\mathrm{NC}} \subsetneq 
\mathcal{F}_{\mathrm{Q}} \subsetneq 
\mathcal{F}_{\mathrm{G}}\subsetneq 
\mathcal{F}_{\mathrm{A}}.
\]

\noindent
A standard method for distinguishing correlations arising from different physical theories is to consider linear functionals of probabilities associated with a set of events. 
The most well-known example of such a construction is the Clauser–Horne–Shimony–Holt (CHSH) inequality \cite{PhysRevLett.23.880}, which separates the correlations achievable within quantum theory from those permitted by noncontextual (classical) models. 
Given a set of unique events $\mathcal{S} = \{s_i\}$ and a collection of real weights $\{w_i\}$, we define the corresponding linear functional as
\begin{equation}
    \mathcal{I}_{\mathcal{S}, w}[f] := \sum_{s_i \in \mathcal{S}} w_i\, f(s_i).
\end{equation}
A \emph{noncontextual inequality} is then an upper bound of the form
\begin{equation}
    \mathcal{I}_{\mathcal{S}, w}[f] \leq B_{\mathrm{NC}},
\end{equation}
which holds for all $f \in \mathcal{F}_{\mathrm{NC}}$, where $\mathcal{F}_{\mathrm{NC}}$ denotes the set of correlations compatible with a noncontextual model, and $B_{\mathrm{NC}} \in \mathbb{R}$ is a constant determined by the structure of $\mathcal{S}$ and $w$. 
Equivalently, we write $\mathcal{I}_{\mathcal{S}, w}(\mathcal{F}_{\mathrm{NC}}) \leq B_{\mathrm{NC}}$ to denote the tightest possible bound achievable by noncontextual correlations. 
For the corresponding quantum correlations, the analogous quantity $\mathcal{I}_{\mathcal{S}, w}(\mathcal{F}_{\mathrm{Q}})$ is bounded by $B_{\mathrm{Q}}$. 
When all weights are equal to unity, $w_i = 1$ for all $i$, we use the shorthand notation $\mathcal{I}_{\mathcal{S}}[f]$.

It is now possible to state the main Theorem that enables us to employ the exclusivity graph to characterise the different classes of correlations.
\begin{theorem}\label{theorem:bell_ineqs} (CSW paper \cite{10.1103/physrevlett.112.040401})
    Given a set of events $S\subseteq\Lambda$, its associated exclusivity graph $\mathcal{G}_S$, positive real-valued weights $w\in\mathbb{R}_{>0}^{|S|}$ associated with each event, and concept $f:S\rightarrow [0,1]$, we have the following bounds for noncontextual (NC), quantum (Q) and general (G) probabilistic theories:
    \begin{equation}
        \mathcal{I}_{\mathcal{S}, w}[f] = \sum_{s\in S} w_i f(s) \overset{\mathrm{NC}}{\leq} \alpha(\mathcal{G}_S, w) \overset{\mathrm{Q}}{\leq} \vartheta(\mathcal{G}_S, w) \overset{\mathrm{G}}{\leq} \alpha^*(\mathcal{G}_S, w),
    \end{equation}
    where $\alpha$, $\vartheta$, $\alpha^*$ are the weighted- independence, Lovasz and fractional packing numbers of the graph $\mathcal{G}_S$.
\end{theorem}

\noindent For notational simplicity we denote the bounds as $B_\mathcal{T}(\mathcal{G}_S, w)$ for $\mathcal{T}\in \{\mathrm{NC}, \mathrm{Q}, \mathrm{G}\}$, i.e. $B_\mathrm{Q}(\mathcal{G}_S, w) = \vartheta(\mathcal{G}_S, w)$, etc.

The change to orthogonal events over a particular sum of events 
Finally we show a simple result that will become useful in simplifying the bound on the sampling complexity.
\begin{lemma}\label{lemma:no_weights_needed}
    Given a set of events $S=\{s_1,...,s_\ell,...,s_k\}$ such that $X(s')\neq X(s''), \forall s', s''\in \mathcal{S}$, for any $\ell\in[k]$,
    \begin{equation}\label{eq:ortho_min_eq}
        B_\mathcal{T}\left(\mathcal{G}_{\{s_1,...,\perp(s_\ell),...,s_k\}}\right) = B_\mathcal{T}\left(\mathcal{G}_{\{s_1,...,\perp(s_\ell),...,s_k\}}, w'\right)
    \end{equation}
    where $w'$ is the associated weighting  for events in $\widehat S =\{s_1, ..., \perp(s_\ell), ...,s_k\}$ such that $w_i = \delta_{s_i\in S} + \delta_{s_i\in \widehat S}$ for all $s_i\in \widehat S$. 
\end{lemma}
\begin{proof}
    We know $\perp(s_\ell) \,\cap \, \{ s_i\}_{i\in[k]}=\emptyset$, as events have unique contexts, i.e. $X(s')\neq X(s''), \forall s', s''\in \mathcal{S}$. Hence $w_i =1$ for all $i$ on the RHS of \eqref{eq:ortho_min_eq} thereby demonstrating the equality. 
\end{proof}
The benefit of this result is that in this work we do not need to account for weighted variations of the graphical properties used to bound the sampling complexity. Note that the inclusion of the condition $X(s')\neq X(s''), \forall s', s''\in \mathcal{S}$ is critical in Lemma \ref{lemma:no_weights_needed} and therefore the PAC learning task in \ref{task:main}.

\section{Introduction to Generalisation Bounds}

The empirical Rademacher complexity for a given set of events $S:=\{s_1, ..., s_k\}$ and a family of functions $\mathscr{L}$ (we use $\mathscr{L}$ as they will refer to loss functions) is given by, 
\begin{equation}
    \mathcal{R}_S({\mathscr{L}}) = \mathbb{E}_\sigma\left[ \sup_{\ell \in \mathscr{L}} \left(  \frac{1}{k}\sum_{i=1}^k \sigma_i \ell(s_i) \right) \right]
\end{equation}
where $\sigma_i \in \{-1, +1\}$. The uniform convergence for any class of bounded real-valued functions is characterised by the following result:
\begin{theorem}[Theorem 3.1 \cite{10.1007/s00362-019-01124-9}]\label{theorem:gen_bound_rad_literature}
    Let $S=\{s_1, ..., s_k\}$ be drawn i.i.d. from a fixed distribution $\mathcal{D}$. For a class of bounded real-valued functions $\mathscr{L}\subseteq \{\ell: \Lambda \rightarrow [a, b]\}$, for every function $\ell\in\mathscr{L}$ with probability greater than $1-\delta$,
    \begin{equation}\label{eq:general_rad_bound}
        \mathbb{E}_{\mathcal{D}} [\ell(s)] \leq \hat{\mathbb{E}}_S[\ell(s)] + 2 \mathcal{R}_S({\mathscr{L}}) + 3\sqrt{\frac{\ln{2/\delta}}{k}}
    \end{equation}
\end{theorem}

This says that excess risk is bounded by how rich the class of functions are. 
Now to employ this bound in a useful way we define $\mathscr{L}$ as being a loss function associated with some class of functions. This way Eq. \eqref{eq:general_rad_bound} bounds the expected error for a hypothesis function from some family of functions. In our case we use the square loss $\mathrm{SL} : \mathbb{R} \times \mathbb{R} \rightarrow \mathbb{R}$ such that $\mathrm{SL}(f(s_i), y_i) := (y_i - f(s_i))^2$ which identifies the error in the hypothesis $f\in \mathcal{F}$. Now we can define the class of functions $\mathscr{L}_\mathcal{F} = \{\ell_f:\Lambda \rightarrow \mathbb{R}\}$ such that $\ell_f(s_i) = \mathrm{SL}(f(s_i), y_i)$ which carries information about the measured $y_i$.

In order to characterise the Rademacher complexity of $\mathcal{F}$ instead of $\mathscr{L}_\mathcal{F}$, we use the following result: 
\begin{lemma}[Lemma 4.2 \cite{10.1007/s00362-019-01124-9}]\label{lemma:function_to_loss_translation}
    Since $\mathrm{SL}$ is L-Lipschitz with $L=4$ we have, 
    \begin{equation}
        \mathcal{R}_S({\mathscr{L}_\mathcal{F}}) \leq 4 \mathcal{R}_S({\mathcal{F}})
    \end{equation}
\end{lemma}
We state one final result that will be useful in the discussion of mixed states.
\begin{lemma}\label{lemma:convex_hull}
    (Convex hull) Let $\mathrm{conv}(\mathcal{F})$ be the convex hull of $\mathcal{F}$, the set of all convex combinations of functions from $\mathcal{F}$. Then, 
    \begin{equation}
        \mathcal{R}_S(\mathrm{conv}(\mathcal{F})) = \mathcal{R}_S({\mathcal{F}})
    \end{equation}
\end{lemma}
Lemma \ref{lemma:convex_hull} has a particularly natural interpretation in our setting. For any fixed measurement description of an event $s$ (e.g., the projector $\pi_s$), the induced prediction rule is linear in the state, $f_\rho(s) = \mathrm{Tr}(\rho \pi_s)$. Hence if $\rho=\sum_i p_i \ket{\psi_i}\bra{\psi_i}$ is a mixed state written as a convex combination of pure states, then,
\begin{equation*}
    f_\rho(s)=\sum_i p_i f_{\ket{\psi_i}}(s),
\end{equation*}
Hence the hypothesis class generated by mixed states is contained in the convex hull of the hypothesis class generated by pure states. Lemma \ref{lemma:convex_hull} therefore implies that allowing mixed states does not increase the empirical Rademacher complexity which means that convex combinations over pure-state behaviours does not enlarge the capacity of the class.
This matches the device-independent perspective of our results. From an operational viewpoint, any mixed state can be realised as the reduced state of a pure state on a larger Hilbert space (a purification \cite{Nielsen_Chuang_2010}), and our analysis being based only on the exclusivity structure, does not include such dimensional information.

\subsubsection{Fat-shattering dimension}

\begin{definition} \textit{(Fat-shattering)}
    A p-concept class $\mathcal{F}$, \textit{$\gamma$-fat-shatters} a set of samples $\{s_1, s_2, ..., s_{k}\} \subseteq\Lambda$ if there exists a set of real numbers $\alpha_1, ..., \alpha_k$ such that, for all $y\in\mathbb{Z}_2^k$, there exists a p-concept $f_\rho \in \mathcal{F}$ such that,
    
    \begin{align}
        f_\rho (s_i) 
        \begin{cases}
          \geq \alpha_i + \gamma \text{ , if } y_i = 0\\
          \leq \alpha_i - \gamma \text{ , if } y_i = 1
        \end{cases}
        \\
       \Leftrightarrow (-1)^{y_i} \big[ f_\rho (s_i) - \alpha_i \big] &\geq \gamma \label{eq:fat_shat_simpl}
    \end{align}
    for all $i\in[k]$.
\end{definition}

\begin{definition}\label{def:fat_shat_dim}
    The \textit{$\gamma$-fat-shattering dimension} of a concept class $\mathcal{F}$ is the size of the largest $\gamma$-fat-shattered set and is denoted by $\mathrm{fat}_\mathcal{F}(\gamma)$. 
\end{definition}

\begin{theorem}\label{theorem:bartlett}[Corollary 3.3 \cite{anthony2000function}]
    Let $\mathcal{F} \subseteq [0,1]^\Lambda$ be a class with finite fat–shattering function $\mathrm{fat}_{\mathcal{F}}(\cdot)$. Fix parameters $\gamma,\eta,\epsilon,\delta \in (0,1)$. Then there exists an absolute constant $K>0$ such that,
for any target $f^\star:\Lambda \to [0,1]$ and any distribution $\mathcal{D}$ on $\Lambda$, if the sample size
\begin{equation}
    N \;\ge\;  \frac{K}{\epsilon}\left( \log \frac{1}{\delta} \;+\; \mathrm{fat}_{\mathcal{F}}(\gamma/8) \,\log^{2}\frac{\mathrm{fat}_{\mathcal{F}}(\gamma/8) }{\gamma\epsilon} \right),
\end{equation}
then with probability at least $1-\delta$ over independent samples $\{s_1,\dots,s_N\}\sim \mathcal{D}$, every $h\in\mathcal{F}$ that approximately interpolates the sample to tolerance $\eta$,
\begin{equation}\label{eq:pointwise_eq}
    \max_{1\leq i\leq N} |h(s_i)-f^\star(s_i)| < \eta,
\end{equation}
therefore obeys the PAC condition,
\begin{equation}
    \Pr\big(\,|h(s)-f^\star(s)|>\eta+\gamma\,\big) \;\le\; \epsilon.
\end{equation}
\end{theorem}

As opposed to general PAC learning problems, interpolation results assume the learner fits the training data as closely as possible. More specifically, interpolation emphasises pointwise accuracy at a specified tolerance -- see Eq. \eqref{eq:pointwise_eq} -- rather than minimising average loss. 
Therefore interpolation bounds for real-valued function learning is able to achieve $1/\epsilon$ dependence, whereas general PAC regression bounds that minimise the expected loss, usually scale like $1/\epsilon^2$ with Rademacher complexity and fat-shattering dimension. Aaronson \cite{doi:10.1098/rspa.2007.0113} subsequently improves this bound with respect to the fat shattering dimension at the expense of $1/\gamma^2\epsilon^2$ scaling -- see Lemma \ref{lemma:aaron_lemma}. We utilise this bound for the main result in our paper (Theorem \ref{theorem:main}).

\section{Constructing a hypothesis state}\label{app:constr_hypo_state}

In the main text we saw that is possible to construct a hypothesis state as a simple regression problem. Here we show that the more accurate form is to assume constraints imposed by quantum theory. Subsequently however, we show that the hypotheses obtained from regression is close to a quantum realisation with error scaling with $1/\sqrt{k}$. 
We finally look at the special case where we are given complete contexts and provide proof for the closed-form expression supplied in the main text.

\subsection{Hypothesis from $\mathcal{F}_Q$}

In order to ensure that we obtain a hypothesis that is realisable by quantum correlations, we are required to find a state that minimises the error against the training data and also lies within the Grötschel-Lovász-Schrijver theta body \cite{GROTSCHEL1986330}. Our solution to this is the following quadratic program that adds an additional minimisation term to the SDP defining the Lovasz number:
\begin{theorem}
    Given a set of training data $\{(s_i, y_i=f^\star(s_i))\}_{i=1}^N$ from unknown state $f$, where $s_i\sim \mathcal{D}$ over finite support $\Lambda=\mathrm{supp}(\mathcal{D})$, and compatibility information embedded in the exclusivity graph $\mathcal{G}$, the hypothesis state that minimises the mean-squared error, and lies within $\mathcal{F}_\mathrm{Q}$, is given by, $\sigma(s_i) = \bar X^\star_{0i}$ where $\bar X^\star$ is the optimal solution to the following convex quadratic program, 
    \[
    \begin{aligned}
    \min_{\;\bar X\in\mathbb{S}^{L+1},\;t\in\mathbb{R}}\qquad
    & -\,t \;+\; \frac{\lambda}{2}\sum_{k=1}^N\big(\bar X_{0\,v_k}-y_k\big)^2\\
    \text{s.t.}\qquad
    & \bar X \succeq 0,\\
    & \mathrm{diag}(\bar X)=\mathbf{1}\in\mathbb{R}^{L+1},\\
    & \bar X_{ij}=0\quad\text{for all }i\neq j\text{ with }(i,j)\notin E(\mathcal{G}),\\
    & \bar X_{0i}\;\ge\; t\qquad\text{for all }i=1,\dots,L.
    \end{aligned}
    \]
    where $\lambda>0$ and the entries $\bar X_{0i}$ are the probabilities assigned to all events $s_i\in \Lambda$.
\end{theorem}
Setting $\lambda=0$ gives the well-known “handle” SDP for $\vartheta(G)$ with the optimal $t_\star$ giving $t_\star=1/\sqrt{\vartheta(G)}$.
Note, the program is clearly convex as the original SDP for $\vartheta$ is convex and the objective is the sum of a linear term in $t,\bar X$ and a squared-error term.

\subsection{Special Case: Complete contexts}

The linear equality constraints can be written as $A\beta = 1$ where $A\in \mathbb{Z}_2^{m\times L}$ selects the events in each context such that $ A_{j,i} = 1 $ if $ i \in C_j $ and $ A_{j,i} = 0 $ otherwise. The QP therefore becomes,  
\begin{align}
    \min_{\beta\in [0,1]^{L}}&|| y - X\beta||_2^2 + \lambda ||\beta||^2_2 \label{eq:complete_context_reg_prob}\\
    \text{s.t., }& A\beta = \mathbf{1}_L, \nonumber \\ 
    & 0\leq\beta_i\leq 1 \nonumber.
\end{align}
When the constraints $0\leq \beta_i \leq 1$ are inactive (i.e., the optimal solution lies in the interior of the feasible set), a closed-form expression for the optimal coefficients can be obtained. Since we are interested in a hypothesis for the PAC learning scenario, the assumption of $0< \beta_i < 0$ gives solutions arbitrarily close to possible states on the Grötschel-Lovász-Schrijver theta body of the exclusivity graph. Hence by looking at the dual of the problem \eqref{eq:complete_context_reg_prob}, we have the following closed expression on the unique optimal solution, $\beta^\star$:
\begin{lemma}\label{lemma:ridge_closed_form}
Let $ Q = X^\top X + \lambda I_L $ and $ g = X^\top y $.   
Suppose the unique minimiser $\beta^\star$ of \eqref{eq:complete_context_reg_prob} satisfies $0 < \beta_i^\star < 1$ for all $i$. Then $\beta^\star$ and its associated Lagrange multipliers $ \nu^\star \in \mathbb{R}^m $ give the closed-form expression for the optimal coefficients as, 
\begin{equation}
\beta^\star = Q^{-1}\!\left(g - \tfrac{1}{2}A^\top \nu^\star\right),
\label{eq:beta_closed_form}
\end{equation}
where the dual variable $\nu^\star$ is uniquely determined as the solution to
\begin{equation}
(A Q^{-1} A^\top)\nu^\star = 2(A Q^{-1} g - \mathbf{1}_L).
\label{eq:nu_closed_form}
\end{equation}
\end{lemma}
\begin{proof}
We derive the Lemma using the Karush--Kuhn--Tucker (KKT) optimality conditions \cite{boyd2004convex}.  
Under the assumption that the constraints $0 < \beta_i^\star < 1$ are inactive, the Lagrangian of \eqref{eq:complete_context_reg_prob} is given by,
\begin{equation}
\mathcal{L}(\beta, \nu)
= \|y - X\beta\|_2^2 + \lambda \|\beta\|_2^2 + \nu^\top(A\beta - \mathbf{1}_L),
\label{eq:Lagrangian}
\end{equation}
where $\nu \in \mathbb{R}^m$ are the Lagrange multipliers associated with the constraints $A\beta = \mathbf{1}_L$.
Now by expanding out $||\cdot||_2^2$ and removing the constant term $y^\top y$, we can equivalently write,
\begin{equation}
\mathcal{L}(\beta, \nu) = \beta^\top Q \beta - 2 g^\top \beta + \nu^\top(A\beta - \mathbf{1}_L).
\label{eq:Lagrangian_expanded}
\end{equation}
The first-order optimality (stationarity) condition with respect to $\beta$ is
\begin{equation}
\nabla_\beta \mathcal{L} = 2Q\beta - 2g + A^\top \nu = 0,
\label{eq:stationarity}
\end{equation}
which can be rearranged as
\begin{equation}
Q\beta = g - \tfrac{1}{2}A^\top \nu.
\label{eq:stationarity2}
\end{equation}
Now, multiplying both sides of \eqref{eq:stationarity2} by $Q^{-1}$ and substituting into the feasibility condition gives us,
\[
A Q^{-1} (g - \tfrac{1}{2}A^\top \nu) = \mathbf{1}_L,
\]
which can be reorganised to be,
\[
(A Q^{-1} A^\top)\nu = 2(A Q^{-1} g - \mathbf{1}_L),
\]
giving the unique dual solution $\nu^\star$. Substituting into~\eqref{eq:stationarity2} recovers $\beta^\star$, establishing~\eqref{eq:beta_closed_form}--\eqref{eq:nu_closed_form}.
\end{proof}

Lemma \ref{lemma:ridge_closed_form} characterises the unique solution of~\eqref{eq:complete_context_reg_prob} when the inequality constraints are inactive. In practice, if any $\beta_i^\star$ fall outside the interval $[0,1]$, one must solve the full quadratic program using active-set or projected-gradient methods. Nevertheless, the closed-form expression \eqref{eq:beta_closed_form} provides a useful analytical reference point.

There is in fact further structure that we can exploit; namely, $X$ is sparse and is the one-hot-encoding of the space of events. This leads us to the main result of this section: an expression for a hypothesis state given a set of $N$ samples.

\begin{theorem}
    Given a set of training data $\{(s_i, f^\star(s_i))\}_{i=1}^N$ from unknown state $f$, where $s_i\sim \mathcal{D}$ over finite support $\Lambda=\mathrm{supp}(\mathcal{D})$, and compatibility information embedded in $A\in \mathbb{Z}_2^{m\times L}$ such that $Af=\mathbf{1}_L$ for any state $f$, the hypothesis state that minimises the mean-squared error and satisfies the exclusivity constraints between events is given by, 
    \begin{equation}
        \sigma(s_i) = \frac{1}{n_i + \lambda}\left(g_i - \sum_{j:A_{ji}=1} \mu_j^\star \right)
    \end{equation}
    where $\mu^\star_j := [(AQ^{-1}A^\top)^{-1}(AQ^{-1}g - \mathbf{1}_L )]_j$, $ Q := X^\top X + \lambda I_L $, $g_i:=\sum_{j:X_{ji}=1}y_j$ is the aggregation of probabilities sampled for each event, $n\in \mathbb{N}^L$ counts the number of measurements for each of the $L$ events, and $\lambda>0$ is the regularisation parameter to enable a unique solution. 
\end{theorem}
\begin{proof}
    This follows quite simply from Lemma \ref{lemma:ridge_closed_form} with additional simplifications gained from the structure of the encoding of events. More specifically, clearly $X^\top X = \mathrm{diag}(n_i)$ where $n_i$ are the number of measurements for the $i^\mathrm{th}$ event. Hence $Q_{ii} = n_i + \lambda$ and $g_i:=\sum_{j:X_{ji}=1}y_j$. 
    We rearrange \eqref{eq:nu_closed_form} for $\nu^\star$ and substitute into \eqref{eq:beta_closed_form}. With the above simplifications, this proves the Theorem. 
    
\end{proof}

\subsection{Distance between $\sigma\in\mathcal{F}_A$ and optimal quantum realisation}\label{app:dist_betw_opt_qua_real}

Here we provide the proof of the Lemma in the main text where we bound the distance of the hypothesis from the set of quantum realisable correlations. We restate the Lemma for convenience: 
\begin{lemma}
    Let there be an orthogonal representation $\{\Pi_s\}_{s\in S}$ by projectors on $\mathbb{C}^d$ with $\Pi_u\Pi_v=0$ whenever $\{u,v\}\in E(\mathcal{G})$ and density matrix $\rho^\star$ that realises $f^\star$, i.e. $f^\star(s) = \Tr (\rho^\star\Pi_s)$. Given training data $S=\{(s_i, f^\star(s_i))\}_{i=1}^N$, for any hypothesis $\sigma$ that minimises $\frac{1}{N}\sum_{i=1}^N |\sigma(s_i)-f^\star(s_i)|=0$, then for any $\gamma>0$,
    \begin{align}
    \Pr_{s\sim \mathcal{D}} \Big[\mathrm{dist}\!\bigl(\sigma,\mathcal{F}_Q\bigr)>\gamma\,\Big]
    &\leq 2\exp\left(-\frac{N}{2}\Big(\gamma-\frac{2}{\sqrt{N}}\Big)^2\right)\label{eq:lemma_eq_1}\\
    &\leq
    2\,\exp\!\left(-\frac{N\,\gamma^2}{8}\right)\quad\text{whenever }N\geq \frac{16}{\gamma^2}.\label{eq:lemma_eq_2}
    \end{align}
    where $\mathrm{dist}(\sigma, \mathcal{F}) := \inf_{h\in\mathcal{F}}{R}(h,\sigma)$ describes the distance of the hypothesis from the region of quantum realisable states.  
\end{lemma}
\begin{proof}
    In Lemma \ref{lemma:bound_on_rademacher_quantum} we show that the Rademacher complexity for quantum functions are bounded by $\sqrt{\frac{1}{N}}$. This enables us to state the generalisation error using \eqref{eq:general_rad_bound} against the hypothesis state, then for any quantum realisable function $h_\rho \in \mathcal{F}_Q$ with probability greater than $1-\delta$,
    \begin{equation}\label{eq:some_equation}
        R(\sigma, h_\rho) - \widehat R_S (\sigma, h_\rho) \leq \frac{2}{\sqrt{N}}+ 3\sqrt{\frac{\ln{2/\delta}}{N}}.
    \end{equation}
    It is clear that this holds also for the state that is the minimum distance from the hypothesis state $\sigma$ as well as $f^\star$. Since $\widehat{\mathcal{R}}_S(\sigma,f)\le \widehat{\mathcal{R}}_S(f,f)=0$, we therefore take the minimum of \eqref{eq:some_equation} and have with probability greater than $1-\delta$, 
    \begin{equation}\label{eq:second_equ}
        \mathrm{dist}(\sigma, \mathcal{F}) \leq \frac{2}{\sqrt{N}}+ 3\sqrt{\frac{\ln{2/\delta}}{N}}
    \end{equation}
    The translation of this into PAC guarantee form is now trivial, i.e. for $\delta>0$, Eq. \eqref{eq:second_equ} implies, 
    \begin{equation}
        \Pr\left[\mathrm{dist}(\sigma, \mathcal{F}) > \frac{2}{\sqrt{N}}+ 3\sqrt{\frac{\ln{2/\delta}}{N}} \, \right] \leq \delta
    \end{equation}
    By taking $\gamma = \frac{2}{\sqrt{N}}+ 3 \sqrt{\frac{\ln{2/\delta}}{N}}$  and rearranging for $\delta$ this is equivalent to Eq. \eqref{eq:lemma_eq_1}. Finally, by taking $N\geq \frac{16}{\gamma^2}$ we have $-\frac{N}{2}\Big(\gamma-\frac{2}{\sqrt{N}}\Big)^2 \leq -\frac{N}{2}\Big(\gamma-\gamma/2\Big)^2 = -N\gamma^2/8$, thereby proving Eq. \eqref{eq:lemma_eq_2} 
\end{proof}

\section{Distribution-dependent generalisation bounds}\label{app:distr_dep_gen_bound}

To quantify the relative richness of the function classes corresponding to noncontextual and quantum models, we examine their Rademacher complexities. This will enable us to prove Theorem \ref{theorem:gen_gap_bound} from the main text. We show the following critical Lemma.

\begin{lemma}\label{lemma:rad_comp_quantum}
    Given a set of events $S=\{s_1, ..., s_N\}$ drawn from some unknown distribution $\mathcal{D}$ such that $X(s')\neq X(s''), \forall s', s''\in \mathcal{S}$, for theory $\mathcal{T}$ the Rademacher complexity is given by, 
    \begin{equation}\label{eq:pretty_cool_equation}
        \mathcal{R}_S({\mathcal{F}_\mathcal{T}}) \leq \frac{1}{N} \mathbb{E}_\sigma\left[B_{\mathcal{T}}( \mathcal{G}_{\hat{S}_\sigma})\right] - \frac{1}{2}
    \end{equation}
    where $\sigma \in \{-1, +1\}^N$.
\end{lemma}
\begin{proof}
    The Rademacher complexity for a set of events $S=\{s_1, ..., s_N\}$ is, 
    \begin{align*}
        \mathcal{R}_S({\mathcal{F}_\mathcal{T}}) &= \mathbb{E}_\sigma\left[ \sup_{f \in \mathcal{F}_\mathcal{T}} \left(  \frac{1}{N}\sum_{i=1}^N \sigma_i f(s_i) \right) \right] \\
        &= \frac{1}{N}\mathbb{E}_\sigma\left[ \sup_{f \in \mathcal{F}_\mathcal{T}} \left(  \sum_{i=1}^N  f\left(\hat{s}^{(\sigma_i)}_i\right) - \sum_{i=1}^N (1- \sigma_i)/2 \right) \right]\\
        &= \frac{1}{N}\mathbb{E}_\sigma\left[ \sup_{f \in \mathcal{F}_\mathcal{T}} \left(  \sum_{i=1}^N  f\left(\hat{s}^{(\sigma_i)}_i\right) \right) \right] - \frac{1}{N}\mathbb{E}_\sigma\left[ \sum_{i=1}^N (1- \sigma_i)/2 \right]\\
        &= \frac{1}{N}\mathbb{E}_\sigma\left[ \sup_{f \in \mathcal{F}_\mathcal{T}} \left(  \mathcal{I}_{\left\{\hat{s}^{(\sigma_i)}_i\right\}} [f] \right) \right] - \frac{1}{2}\\
        &= \frac{1}{N} \mathbb{E}_\sigma\left[B_{\mathcal{T}}( \mathcal{G}_{\hat{S}_\sigma})\right] - \frac{1}{2}
    \end{align*}
    where in the last line we use the fact that the supremum of $\mathcal{I}_{\left\{\hat{s}^{(\sigma_i)}_i\right\}} [f]= \sum_{i=1}^N  f\left(\hat{s}^{(\sigma_i)}_i\right)$ is exactly given by the independence number and Lovasz number for noncontextual and quantum theories respectively, with weights excluded using Lenma \ref{lemma:no_weights_needed}. This is denoted in generality by the number $B_{\mathcal{T}}( \mathcal{G}_{\hat{S}_\sigma})\in \mathbb{R}$. Note that it is known that there exists a realisation for which the supremum is attained \cite{10.1103/physrevlett.112.040401}.
\end{proof}
\begin{corollary}
    Let a set of events $S=\{s_1, ..., s_N\}$ be drawn from a fixed distribution $\mathcal{D}$ such that $X(s')\neq X(s''), \forall s', s''\in \mathcal{S}$, and a class of loss functions defined by $\ell(s):=(h(s)-f^\star(s))^2$ for hypothesis $h\in \mathcal{F}_Q$ against the unknown state $f^\star \in \mathcal{F}_Q$. With probability greater than $1-\delta$ the generalisation gap is bounded by, 
    \begin{equation}
        \mathbb{E}_{\mathcal{D}} [\ell(s)] - \hat{\mathbb{E}}_S[\ell(s)] \leq  \frac{8}{N} \mathbb{E}_\sigma\left[\vartheta( \mathcal{G}_{\hat{S}_\sigma})\right] + 3\sqrt{\frac{\ln{2/\delta}}{N}} 
    \end{equation}
\end{corollary}
\begin{proof}
    This follows trivially from Theorem \ref{theorem:gen_bound_rad_literature}, Lemma \ref{lemma:function_to_loss_translation} and \ref{lemma:rad_comp_quantum}. Note the constant term from Eq. \eqref{eq:pretty_cool_equation} is removed.
\end{proof}

The expectation value, $\mathbb{E}_\sigma\left[\vartheta( \mathcal{G}_{\hat{S}_\sigma})\right]$, can be bounded by the known Rademacher complexity of general quantum functions:

\begin{lemma}\label{lemma:bound_on_rademacher_quantum}
    In a scenario with complete contexts, the empirical Rademacher complexity for quantum functions $\mathcal{F}_Q$ are bounded by,
    \begin{equation}
        \mathcal{R}_S({\mathcal{F}_\mathrm{Q}}) \leq \sqrt{\frac{1}{N}}, 
    \end{equation}
    thereby bounding the expected Lovasz number, 
    \begin{equation}\label{eq:exp_lov_num_bound}
        \mathbb{E}_\sigma\left[\vartheta( \mathcal{G}_{\hat{S}_\sigma})\right] \leq \sqrt{N}+ N/2
    \end{equation}
\end{lemma}
\begin{proof} \cite{10.1038/s41467-021-22539-9}
    We substitute the specific form of the function,
    \begin{align*}
        \mathcal{R}_S({\mathcal{F}_\mathrm{Q}}) &= \mathbb{E}_\sigma\left[ \sup_{\rho\in\mathcal{H}} \left(  \frac{1}{N}\sum_{i=1}^N \sigma_i \langle \rho, \pi( s_i) \rangle \right) \right] \\
        &\leq \mathbb{E}_\sigma\left[ \sup_{\rho\in\mathcal{H}} \left(  \frac{1}{N}   \| \rho\| \left\|\sum_{i=1}^N \sigma_i \pi(s_i) \right\| \right)   \right] \\
        &\leq \mathbb{E}_\sigma\left[  \frac{1}{N}   \sqrt{\sum_{i=1}^N \sum_{j=1}^N \sigma_j \sigma_i \langle \pi(s_i) ,\pi(s_j)\rangle }    \right] \\
        &\leq   \frac{1}{N}   \sqrt{\mathbb{E}_\sigma\left[\sum_{i=1}^N \sum_{j=1}^N  \sigma_j \sigma_i\langle \pi(s_i) ,\pi(s_j)\rangle     \right]} \\
        &= \sqrt{1/N}
    \end{align*}
    We use Cauchy-Schwartz inequality in the second line, third line uses the fact $\| \rho\| = 1$ and expands the def of the norm, the fourth line uses Jensen's inequality and the fact that the square root is convex to take the expectation value inside the square root, the last line uses the fact that only the diagonal terms ($i=j$) do not average out to zero.
    Now combining this result with Lemma \ref{lemma:rad_comp_quantum} for quantum $\mathcal{F}_Q$ gives the bound on the expected Lovasz number in \eqref{eq:exp_lov_num_bound}.
\end{proof}

\section{Proof of Theorem \ref{theorem:main}: Distribution-independent sampling complexity}\label{app:fat_section}

We begin with Aaronson’s refinement of the interpolation-learning results of Anthony et al. \cite{anthony2000function} (see Theorem \ref{theorem:bartlett}) and Bartlett et al. \cite{BARTLETT1998174}. In particular, Aaronson \cite{doi:10.1098/rspa.2007.0113} provides a sufficient sample-complexity condition that guarantees the existence of an algorithm whereby the minimisation of the empirical error from the training data outputs a hypothesis state satisfying the PAC condition. Here we modify the result to fit the language of our paper
\begin{lemma}\label{lemma:aaron_lemma}[Corollary 2.4 \cite{doi:10.1098/rspa.2007.0113}]
    Suppose events $\mathcal{S}=\{s_1, ..., s_N\}$ are sampled independently from probability measure $\mathcal{D}$ over sample space $\Lambda_\mathcal{D}$, $\mathcal{F}$ be a class of functions and fix $f^\star\in \mathcal{F}$. For fixed error parameters $\epsilon, \gamma > 0$, $\eta\geq0$, where $\gamma\epsilon\geq 7\eta$, any hypothesis $\sigma \in \mathcal{F}$ that satisfies $|f^\star(s) - \sigma(s)|\leq \eta,\,\forall s\in \mathcal{S}$, there exists $K>0$ such that,
    \begin{equation}
        \Pr_{s\sim \mathcal{D}}\left( \vert \sigma(s) - f^\star(s) \vert > \gamma  \right) \leq \epsilon
    \end{equation}
    with probability greater than $1-\delta$, given that, 
    \begin{equation}
        N \geq \frac{K}{\gamma^2 \epsilon^2} \left( \mathrm{fat}_\mathcal{F}\left(\frac{\gamma\epsilon}{35}\right)\log^2\frac{1}{\gamma\epsilon} + \log\frac{1}{\delta}\right).
    \end{equation}
\end{lemma}

\noindent We now compute $\gamma$-fat-shattering dimension of the function classes associated with general probability theories. To do this we first provide a necessary condition for a set of events to be fat-shattered. 
\begin{theorem}\label{theorem:bound_gamma}
Let $B_{\mathcal{T}}$ denote the Bell-inequality bound for some probability theory $\mathcal{T}\in\{\mathrm{NC}, \mathrm{Q}, \mathrm{G}\}$. A set of $N$ events $\mathcal{S}:=\{s_1, ..., s_N\}\subseteq \Lambda$ where  $X(s')\neq X(s''), \forall s', s''\in \Lambda$, are $\gamma$-fat-shattered by $\mathcal{F}_\mathcal{T}$ only if, 
    \begin{equation}\label{eq:bound_gamma}
        \gamma + \frac{1}{2} \leq \frac{1}{N}\min_{y\in \mathbb{Z}_2^N}[B_{\mathcal{T}}(\mathcal{G}_{\hat{\mathcal{S}}_y})]
    \end{equation}
\end{theorem}
\begin{proof}
    If $\mathcal{F}$ $\gamma$-fat shatters $\{s_1, ..., s_N\}$ then it must satisfy Eq. \eqref{eq:fat_shat_simpl} for all $i\in [N]$. We now show that this fat-shattering condition can be related to Bell and noncontextual inequalities and thereby restrict the allowed values of $\gamma$ for any theory. To show this we take the sum over all $i\in[N]$,
    \begin{align}
        \sum_{i\in[N]}(-1)^{y_i} \big[ f_{\rho_y} (s_i) - \alpha_i \big] &\geq N\gamma \nonumber\\
        \sum_{i\in[N]} f_{\rho_y} \left(\hat{s}^{(y_i)}_i\right) - \sum_{i\in[N]}(-1)^{y_i} \alpha_i + y_i &\geq N\gamma  \nonumber \\
        \sum_{i\in[N]} f_{\rho_y} \left(\hat{s}^{(y_i)}_i\right) &\geq N(\gamma + \beta_{\alpha, y}) \label{eq:proof_bound_fat}
    \end{align}
    where in the last line we let $\beta_{\alpha, y} := \frac{1}{N}\sum_{i\in[N]}(-1)^{y_i} \alpha_i + y_i\geq 0$ as $0\leq\alpha_i \leq 1$, and where we have defined the set of events $\hat{\mathcal{S}}_y=\{\hat{s}^{(y_i)}_i\}_{i\in[N]}$ as,
    \begin{equation}
        \hat{s}^{(y_i)}_i := \begin{cases}
            s_i \text{ , if } y_i = 0\\
            s_i^\perp \text{ , if }y_i = 1
        \end{cases}
    \end{equation}
    for all $i\in[N]$. The LHS of Eq. \eqref{eq:proof_bound_fat} is precisely the sum of probabilities assigned to events in some Bell inequality and therefore we can upper bound this term using Theorem \ref{theorem:bell_ineqs} and Lemma \ref{lemma:no_weights_needed}, 
    \begin{equation}\label{eq:proof_bound_fat_bell}
        B_{\mathcal{T}}(\mathcal{G}_{\hat{\mathcal{S}}_y})\geq k(\gamma + \beta_{\alpha, y})
    \end{equation}
    which must hold for all $y\in \mathbb{Z}_2^k$. The tightest bound is therefore minimised by $y$, $ \gamma \leq \frac{1}{k} \min_{y\in \mathbb{Z}_2^k}[B_{\mathcal{T}}(\mathcal{G}_{\hat{\mathcal{S}}_y}) - \beta_{\alpha, y}]$. If we let $\alpha_i =1/2$ for all $i\in[k]$ then we obtain the result. 
\end{proof}

\begin{lemma}\label{lemma:fat_shat_dim_general}
    The $\gamma$-fat-shattering dimension for concept class $\mathcal{F}_\mathcal{T}$ is bounded by, 
    \begin{align}
    \mathrm{fat}_{\mathcal{F}_\mathcal{T}}(\gamma)  &\leq \max \left\{ |S'| \Big\vert S'\subseteq \Lambda \text{ and } \frac{\min_y B_{\mathcal{T}}(\mathcal{G}_{S_y'})}{|S'|} \geq \gamma+\frac{1}{2}\right\}\label{eq:fat_shat_bound} \\
    &\leq \frac{B_{\mathcal{T}}(\mathcal{G}_{\Lambda})}{\gamma+1/2}\label{eq:second_inequality}
    \end{align}
\end{lemma}
\begin{proof}
From Theorem \ref{theorem:bound_gamma} we know that if a set of $k$ events are $\gamma$-fat shattered, then they must satisfy Eq. \eqref{eq:bound_gamma}. By definition \ref{def:fat_shat_dim} the fat shattering dimension is the largest possible set of events that can be fat-shattered. Hence, Eq. \eqref{eq:fat_shat_bound} follows by definition. Note that since Theorem \ref{theorem:bound_gamma} is a necessary (but not sufficient) condition for events to fat-shatter, we get an upper bound on the fat-shattering dimension.

For the second inequality, fix any $S'\subseteq \Lambda$ satisfying the constraint in \eqref{eq:fat_shat_bound}. For each $y$, we have $S'_y \subseteq S' \subseteq \Lambda$, so $\mathcal{G}_{S'_y}$ is an induced subgraph of $\mathcal{G}_{\Lambda}$. By monotonicity of $B_{\mathcal{T}}$ under induced subgraphs,
\begin{equation*}
    B_{\mathcal{T}}(\mathcal{G}_{S'_y}) \leq B_{\mathcal{T}}(\mathcal{G}_{\Lambda})
\quad\text{for all } y,
\end{equation*}
and hence $\min_y B_{\mathcal{T}}(\mathcal{G}_{S'_y}) \leq B_{\mathcal{T}}(\mathcal{G}_{\Lambda})$.
Combining this with the constraint gives us,
\begin{equation*}
    \left(\gamma+\frac12\right)|S'|
\leq\min_y B_{\mathcal{T}}(\mathcal{G}_{S'_y})\leq
B_{\mathcal{T}}(\mathcal{G}_{\Lambda}),
\end{equation*}
and therefore,
\begin{equation*}
    |S'| \le \frac{B_{\mathcal{T}}(\mathcal{G}_{\Lambda})}{\gamma+\frac12}.
\end{equation*}
Taking the maximum over all feasible $S'$ yields \eqref{eq:second_inequality}.
\end{proof}

The proof of Theorem \ref{theorem:main} is now quite straightforward. We restate it for convenience.
\begin{theorem}
    Suppose that $N$ events $\mathcal{S}=\{s_1, ..., s_N\}$ are sampled independently from probability measure $\mathcal{D}$ with known $\Lambda_\mathcal{D}:=\mathrm{supp}(\mathcal{D})$ and measured on unknown quantum state $f^\star:\Lambda \rightarrow[0,1]$, with training data $\mathcal{Y}=\{(s_i, f^\star(s_i))\}_{i=1}^N$. For fixed error parameters $\epsilon, \gamma > 0$, $\eta\geq0$, where $\gamma\epsilon\geq 7\eta$, any hypothesis state $\sigma\in \mathcal{F}_Q$ that satisfies $|\sigma(s)-f^\star(s)|\leq \eta, \forall s\in \mathcal{S}$, has constant $K>0$ such that, 
    \begin{equation}
        \Pr_{s\sim \mathcal{D}}\left( \vert \sigma(s) - f^\star(s) \vert > \gamma  \right) \leq \epsilon
    \end{equation}
    with probability greater than $1-\delta$, given that, 
    \begin{equation}\label{eq:main_sample_bound}
        N \geq \frac{K}{\gamma^2 \epsilon^2} \left(   \vartheta(\mathcal{G}_{\Lambda_\mathcal{D}})\log^2\frac{1}{\gamma \epsilon} + \frac{1}{2}\log \frac{1}{\delta}\right) \approx \mathcal{O}\left(\frac{\vartheta\left(\mathcal{G}_{\Lambda_\mathcal{D}}\right)}{\gamma^2 \epsilon^2}\right)
    \end{equation}
    where $\vartheta(\mathcal{G}_\Lambda)$ is the Lovasz number of the exclusivity graph $\mathcal{G}_{\Lambda}$.
\end{theorem}
\begin{proof}
    We start by obtaining the bound on the fat-shattering dimension for quantum functions $\mathcal{F}_Q$ by utilising \ref{lemma:fat_shat_dim_general},  replacing $B_{\mathcal{T}}$ with the Lovasz number of $\mathcal{G}_{\Lambda_\mathcal{D}}$, i.e.,  
    \begin{equation}
\mathrm{fat}_{\mathcal{F}_Q}\left(\frac{\gamma\epsilon}{35}\right)  \;\leq\; \frac{\vartheta\left(\mathcal{G}_{\Lambda_\mathcal{D}}\right)}{\gamma \epsilon/35 + 1/2} \;\approx \; 2\,\vartheta\left(\mathcal{G}_{\Lambda_\mathcal{D}}\right)
    \end{equation}
    where we have made the simplification $\tfrac{\gamma\epsilon}{35}<<\tfrac{1}{2}$ for small enough $\gamma\epsilon$. The rest of the proof follows naturally from substituting this bound on the fat-shattering dimension of quantum functions into Lemma \ref{lemma:aaron_lemma}. Note that the factor $2$ has been absorbed into $K$.
\end{proof}

\section{Random exclusivity graphs}\label{app:random}

Beyond highly structured examples that we saw in the main text, it is informative to look at what Theorem \ref{theorem:main} implies for a \textit{random} exclusivity graph. Let $\mathcal{G}$ be drawn at random from an Erd\H{o}s--R\'enyi model on $V$ vertices \footnote{An Erd\H{o}s--R\'enyi random graph on $V$ vertices is a graph generated by fixing a set of $V$ labelled vertices, and then for each pair of distinct vertices $\{u,v\}$ independently including the edge $(u,v)$ with probability $p$ (and omitting it with probability $1-p$). Here $\mathcal{G}$ is sampled according to this model with $p=1/2$, so every potential edge is present or absent with equal probability across pairs.} and interpret $\mathcal{G}$ as an exclusivity graph on $V=|\Lambda_{\mathcal{D}}|$ events. A classical result of Juhasz \cite{10.1007/bf02579314} shows that the Lovasz number of a random graph is of order $\sqrt{V}$. More precisely, there exist absolute constants $c,C>0$ such that with high probability
$c\sqrt{V}\ \le\ \vartheta(\mathcal{G})\ \le\ C\sqrt{V}$,
i.e.\ $\vartheta(\mathcal{G})=\Theta(\sqrt{V})$ for random $\mathcal{G}$ \cite{10.1007/bf02579314}. 
Consequently, for random exclusivity supports, Theorem \ref{theorem:main} yields a distribution-independent sample complexity scaling of
\begin{equation}
    \mathcal{O}\left(\frac{\sqrt{V}}{\gamma^2\epsilon^2}\right).
\end{equation}
\noindent By contrast, the \textit{fractional packing number} $\alpha^*(\mathcal{G})$ can be as large as linear in $V$. 
Therefore, since the learning guarantee for beyond-quantum correlations has graph-dependent factor scales like $\alpha^*(\mathcal{G})$ as seen in Corollary \ref{corollary:nosignalling}, this would give a sample complexity of 
\begin{equation}
    \mathcal{O}\left(\frac{V}{\gamma^2\epsilon^2}\right),
\end{equation}
which is polynomially larger than the scaling for a quantum realisable state. In this sense, random scenarios exhibit \textit{polynomial separation} for PAC learning sample complexities depending on whether we assume quantum or beyond quantum correlations.

\end{document}